\documentclass[%
 reprint,
 superscriptaddress,
 amsmath,amssymb,
 aps,
 prx,
]{revtex4-2}

\usepackage{graphicx}
\usepackage{dcolumn}
\usepackage{bm}
\usepackage{makecell}

\begin{document}

\preprint{APS/123-QED}

\title{Symmetry-Constrained Machine Learning for Identifying Short-Range Correlations from 
Three-Dimensional Difference Pair Distribution Functions (3D-$\Delta$PDFs)}

\author{Yusu Wang}
\email{yswang@anl.gov}
\author{Zachary W. Anderson}
\author{Stephan Rosenkranz}
\affiliation{Materials Science Division, Argonne National Laboratory, Lemont, IL 60439, USA}
\author{Vishwas Rao}
\author{Mohammad Ramadan}
\author{Mihai Anitescu}
\affiliation{Mathematics and Computer Science Division, Argonne National Laboratory, Lemont, IL 60439, USA}%

\author{Raymond Osborn}
\affiliation{Materials Science Division, Argonne National Laboratory, Lemont, IL 60439, USA}%

\date{\today}

\begin{abstract}
The three-dimensional difference pair distribution function (3D-$\Delta$PDF) provides direct real-space 
access to short-range correlations in crystalline materials and is a powerful probe of structural inhomogeneity. 
Although 3D-$\Delta$PDF maps can often be interpreted intuitively and used to guide the development 
of appropriate disorder models without computationally expensive modeling, a detailed visual analysis 
is hindered by the difficulty of interpreting high-dimensional data, the loss of phase information in the measured scattering data, 
and the uncertainty of embedded local disorder orientations. To address these challenges, we have 
developed a symmetry-constrained machine learning architecture to identify short-range structural 
distortion modes from experimental 3D-$\Delta$PDF maps. Convolutional neural networks were trained 
exclusively on maps generated using a physics-based forward model, and the label space comprised the 
complete set of isotropy subgroups of a high-symmetry parent space group. This has been implemented 
in the software package MAPsymm, which has been tested on the results of synchrotron x-ray diffraction 
from disordered materials. In both test cases the top-ranked prediction by all members of the model 
ensemble agreed with structural models proposed by experts through conventional analysis, and the 
lower-ranked candidates are group-theoretically adjacent to them. 
\end{abstract}

\maketitle

\section{Introduction}

Structural inhomogeneity has a profound influence on the properties of a wide range of quantum 
and energy materials, including high-temperature superconductors \cite{keimer2015quantum, PhysRevB.110.214519}, 
ferroelectrics \cite{krogstad2018relation, PhysRevResearch.4.033187, eremenko2025emergent}, 
magnets \cite{Tokura_2006}, and photovoltaics \cite{lanigan2021two, https://doi.org/10.1002/adma.202001069,
celeste2025total}. It is sometimes the precursor to ordering phenomena such as metal-insulator transitions 
(MITs) \cite{imada1998metal} and various density wave-ordered phases \cite{gruner2018density}. 
As many of these systems approach a critical point, 
nanometer-scale domains emerge and grow in size, with a concomitant effect on the electronic structure 
and other properties. Many of these materials exhibit strong electron-electron correlations and 
it is generally difficult to discern whether inhomogeneities are driven by structural 
or electronic degrees of freedom. The connection between structural inhomogeneity and electronic 
correlations remains poorly understood \cite{Osborn2025}.

To better understand the physics underlying certain material properties, an accurate
atomistic description of the local structure is essential, yet obtaining such information, especially 
in a rapid and reliable manner, remains a challenge. Comprehensive models of local order can be
obtained from the analysis of single crystal diffuse scattering, which is often computationally
expensive to model and requires extensive expert knowledge to interpret
\cite{welberry2022}. More recently, polycrystalline pair distribution function (PDF)
analysis has become a routine technique for the characterization of crystalline disorder
\cite{billinge2004atomic, billinge2004beyond, egami2012underneath, keen2020total}. However, 1D-PDFs
become hard or impossible to resolve at large interatomic distances due to spherical averaging
\cite{welberry2022}, and sophisticated modeling is required to separate
contributions from both the average structure and local deviations, and to determine the correlation
length of the short-range order \cite{Osborn2025}.

The development of three-dimensional difference pair distribution function (3D-$\Delta$PDF) analysis 
of single crystal diffuse scattering data
opens up the possibility to tackle this challenge in an intuitive manner without extensive modeling,
potentially accelerating scientific interpretation \cite{weber2012three}. In three-dimensional reciprocal 
space, Bragg peaks are highly localized at integer (\textit{hkl}) values. Therefore, it is easy to 
separate the local deviation from the average structure by removing the Bragg peaks and then filling 
the gaps with interpolations of the surrounding diffuse scattering (a procedure known as``punch and fill'') 
\cite{weber2012three}. The Fourier transform of the filled data generates 3D-$\Delta$PDF, which 
shows the interatomic vector probabilities relative to the average structure. In 3D-$\Delta$PDF 
maps, positive values indicate a higher than average probability, while negative values indicate a 
lower than average probability. By visually examining the spatial distribution of the signals, one 
can propose appropriate local structure models associated with the average structure without much 
modeling, as demonstrated in the works by Krogstad \textit{et al.}\cite{krogstad2020reciprocal} 
and Schmidt \textit{et al.}\cite{Schmidt:ra5126}. In addition, 3D-$\Delta$PDFs allow correlations 
to be determined over a much greater range of length scales than polycrystalline PDFs 
\cite{Osborn2023}. 

\begin{figure*}[htbp]
    \centering
    \includegraphics[width=1\linewidth]{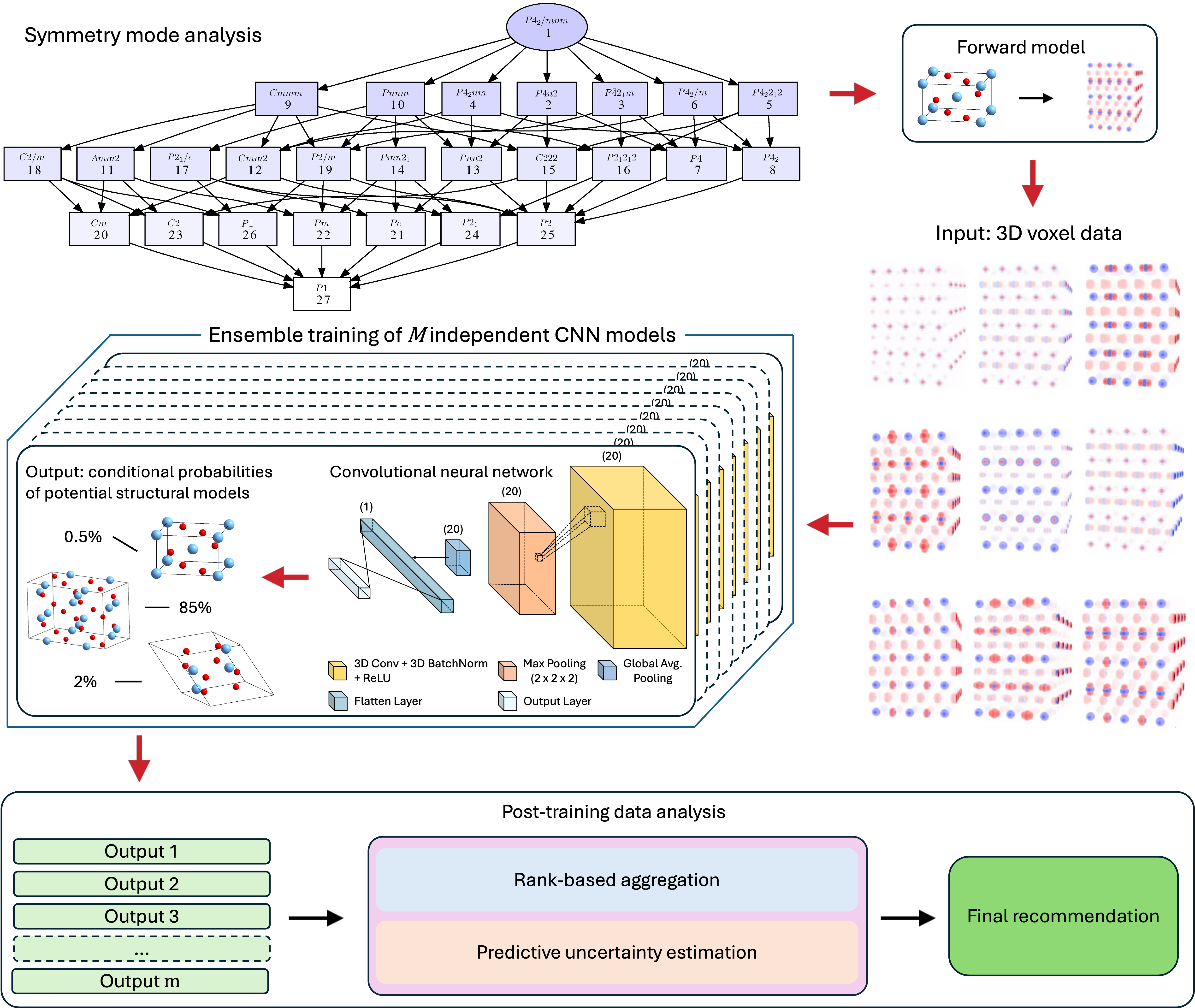}
    \caption{Schematic illustration of the MAPsymm workflow and the CNN model architecture. 
    Given a high-symmetry parent structure, distorted structures whose space groups are 
    subgroups of the high-symmetry structure are generated \textit{via} symmetry mode analysis. 
    Then, 3D-$\Delta$PDF maps of each distortion type are simulated with different sets of 
    displacement amplitudes. These labeled data are used to train an ensemble of 3D CNN classifiers, 
    which is then used to analyze experimental data and predict the potential distortion types. 
    The group-subgroup tree to illustrate symmetry mode analysis was generated using SUBGROUPS 
    available in Bilbao Crystallographic Server \cite{Tasci:tu5056}.}
    \label{fig:fig1}
\end{figure*}

While promising, this approach faces many obstacles in practice. First, 3D-$\Delta$PDF maps capture 
information in three dimensions, making them challenging to visualize and interpret. 
Second, a single map may be consistent with multiple structural configurations, either
because the configurations are homometric \cite{patterson1939homometric} or because of the uncertainties 
in the experimental data and the complexity of real materials \cite{Tucker:th0053}.  
Third, the embedded local distortion may adopt multiple orientations within the parent lattice.
Therefore, the map may exhibit higher symmetry as a result of averaging over multiple domains
\cite{Tsuda_2016}. Last but not least, in many structure types, more than one pair of atoms may 
share the same interatomic vector. Thus, peaks at these
interatomic positions no longer reflect deviations arising from particular interatomic pairs. 

Machine learning (ML) has emerged as an effective approach for addressing a wide range of problems
(\textit{e.g.}, computer vision, natural language processing, speech recognition), and has
demonstrated its promise in the automation of data analysis from neutron and x-ray scattering data
\cite{Liu:ae5065, oviedo2019fast, samarakoon2020machine, doi:10.1021/acs.chemmater.1c01071, 
yu2024ultrafast, doi:10.1073/pnas.2109665119, luo2025donut, guo2025ab}. In this work, we implement 
a machine learning-based computer vision approach to analyze experimental 3D-$\Delta$PDF data in 
response to the challenges of extracting local structural information. Our approach is to simulate maps 
that consist of the symmetry-allowed distortions of a high-symmetry parent structure. According to
Landau theory, such structures have a set of isotropy subgroups of the parent space group, into
which the structure can distort continuously. We identify all such subgroups using
the internet-based software ISODISTORT \cite{isodistort, Campbell:wf5017} and use
them to simulate 3D-$\Delta$PDF maps with a range of symmetry-allowed distortion amplitudes. These
simulations are used as training data for a 3D convolutional neural network (CNN) designed to
classify the types of distortion.

The determination of distorted superstructures \textit{via}
symmetry mode analysis has proved powerful in both conventional crystallographic analysis
\cite{Kerman:sc5045, Neilson:po5036, doi:10.1021/jacs.6b04947, Hamilton:iu5043}, and deep learning
analysis of powder diffraction data \cite{10.1063/4.0001037}. Through this approach, the total
number of free parameters in generating structural distortion models is significantly reduced, ensuring 
that the output model is physically meaningful without requiring further statistical
analysis. Furthermore, the order parameters of the irreproducible representation-induced distortion 
modes can be used to express the free energy of a crystalline solid. Two examples utilizing existing 
experimental data will be discussed in order to demonstrate the model capabilities.

\section{Overview}

The analysis method has been implemented in a Python software package, MAPsymm \cite{MAPsymm2026}. 
Its workflow is illustrated in Figure~\ref{fig:fig1}. The first step of the analysis is to generate
distorted structural models of a high-symmetry parent structure using ISODISTORT to produce 
symmetry-constrained displacements. Each distortion model serves as a class and defines a distinct 
type of physical distortion. The next step is to simulate data using a forward model described 
in the Methods section below. Each structural model defines how the atoms displace, but not how far 
they displace, so we sample a few hundred sets of displacement amplitudes to generate simulated 
training data, comprising 3D voxels in a real-space grid. Note that the number of samples depends on the crystal 
structure. More complex structures, with more distortion parameters, require more samples to   
cover the larger parameter space sufficiently. After training on the simulated data, experimental data is 
given to the model as input.

The ML model is a 3D CNN classifier based on image classification frameworks in computer
vision. Similar to image classification, 3D-$\Delta$PDFs of the same class exhibit
similar features, while 3D-$\Delta$PDFs of different classes generally look very distinct. A few
examples to compare 3D-$\Delta$PDFs of the same and different classes are shown in Figure
S1 of the Supplemental Material. The CNN model consists of one 3D convolution layer, one 3D batch normalization layer, one
rectified linear unit (ReLU) activation layer, one maximum pooling layer, one 3D adaptive average
pooling layer and one fully connected layer. There are 20 feature maps in each layer except the
fully connected layer. The symmetry constraint resides in the label space and in the
generation of the training data, not in the network architecture, \textit{i.e.,} the classifier itself is a
conventional, non-equivariant 3D CNN. 

\section{Methods}

\subsection{Symmetry mode analysis}
The foundation of symmetry mode analysis is the group-subgroup relationship between space groups. 
To study the successive structural phase transitions through Landau theory, one can use the idea 
of a hypothetical parent phase \cite{levanyuk1971phenomenological}. In the observed data, structural 
distortion breaks certain symmetries; thus, the observed space group is an isotropy subgroup of the 
space group of this parent phase. The hypothetical parent phase is usually defined as the average 
structure of the sample being measured in the absence of any disorder. Sometimes, this is a 
high-temperature phase or one in the absence of doping disorder.

We use the software ISODISTORT to generate all possible distortion symmetries of a high-symmetry 
parent structure \cite{isodistort_help}. ISODISTORT implements four methods to carry out different types of symmetry mode analysis. 
In this paper, we demonstrate the usage of method one, which calculates the distortion symmetries 
induced at special \textit{k} points by a single irreducible representation (irrep) of the parent, 
and method three, which takes a user-specified supercell, space group or point 
group as input to generate all possible distortion symmetries of a given parent structure. Although 
one can specify the crystal system, space group and cell information of the 
distortion symmetries, method one does not enforce any user input and therefore can be used to 
calculate the distortion symmetries induced at all special \textit{k} points, assuming there are no coupled 
order parameters. In addition, method three offers a special feature, which returns a subgroup tree 
from the parent space group to the user-defined lowest symmetry group.

The distortion models are described using the symmetry-informed basis of symmetry mode amplitudes, 
which is related to the crystal fractional coordinates by linear transformation. Generally, one mode 
can affect the distortion of multiple atoms and the displacement of one atom can be a linear 
combination of multiple mode amplitudes \cite{Hamilton:iu5043}. One advantage of using distortion 
modes as a basis is that the free energy of a crystalline solid can be expressed using the order 
parameters connecting to these distortion modes. ISODISTORT does not predict the actual distortion 
mode amplitudes \cite{Campbell:wf5017}; therefore, to generate the training data, we sample the 
amplitudes independently using a discrete uniform distribution within a user-defined range.

\subsection{Simulations of 3D-$\Delta$PDF Maps}
3D-$\Delta$PDF maps are related to the 3D-PDF, $P(\mathbf{r})$, an extension of the traditional
Patterson function, which is conventionally computed from Bragg intensities only, to include the diffuse scattering
intensity as well. $P(\mathbf{r})$ represents the autocorrelation of electron density (for x-ray)
or nuclear scattering length density (for neutrons). While crystallographers use only the Bragg
peaks to solve average crystal structures, 3D-$\Delta$PDF maps isolate diffuse scattering to reveal
local structural disorder by removing the Bragg peak intensities before performing the Fourier
transform of the total scattering.

To simulate 3D-$\Delta$PDF maps, the first step is to simulate $P(\mathbf{r})$. Similar to 1D-PDF
\cite{Proffen:gl0603}, we define the 3D-PDF of a given structural model as:
\begin{equation}
    P(\mathbf{r}) = \sum_{i \neq j} \left[ \frac{c_i c_j f_i f_j}{\langle f \rangle^2}\, \delta(\mathbf{r}-\mathbf{r}_{ij}) \right]
\end{equation}
where, $\mathbf{r}_{ij}$ is the mean separation of atoms $i$ and $j$, $c_i$ and $c_j$ are the 
fractional occupancies of atoms $i$ and $j$, $f_i$ and $f_j$ are the scattering factors of atoms $i$ 
and $j$. For x-ray data, $f_i$ is approximated by the total number of electrons of atom $i$ in the 
low-Q limit, while for neutron data, $f_i$ is the coherent scattering length of atom $i$. The average 
scattering factor $\langle f \rangle$ is given by: 
\begin{equation}
    \langle f \rangle = \sum_i \frac{c_i f_i}{N}\
\end{equation}
where $N=\sum_i c_i$ is the number of atoms within one unit cell. The sums run over all atoms in the sample.

Each delta function is convolved with a Gaussian to account for the uncorrelated atomic displacements 
that present in both the undistorted parent structure and the distorted structure, \textit{e.g.}, from thermal motion: 
\begin{equation}
    p(\mathbf{r}) = (2\pi)^{-3/2} |\Sigma|^{-1/2} \exp\left(-\frac{1}{2}\mathbf{r}^\top \Sigma^{-1} \mathbf{r}\right) 
\end{equation}
This function defines the probability distribution of the interatomic vectors between atoms $i$ and $j$. 
The correlations between atom vibration and displacement are parametrized into the symmetry-constrained 
distortion models. Therefore, the covariance $\Sigma$ can be simplified to be the sum of the atomic 
displacement parameters (ADPs) $U$ of each atom, \textit{i.e.}, $\Sigma=U_i+U_j$. In addition, we assume 
isotropic ADPs for every atom in our simulation, that is, $\Sigma = U_{ij}^{iso} I_3$, where $U_{ij}^{iso} = U_i^{iso} + U_j^{iso}$ 
is a scalar and $I_3$ is the identity matrix in three dimension.

The 3D-$\Delta$PDF $\Delta P(\mathbf{r})$ is approximated by the difference between the 3D-PDF of
the distorted structure and the 3D-PDF of the average structure:
\begin{equation}
    \Delta P(\mathbf{r}) = P_\mathrm{SRO}(\mathbf{r}) - P_\mathrm{avg.}(\mathbf{r})
\end{equation}
To account for the domain averaging effect and improve data quality, before being Fourier transformed 
to generate 3D-$\Delta$PDFs, the experimental single crystal diffse scattering data is symmetrized 
according to the Laue group of the parent structure. Accordingly, the 3D-$\Delta$PDF maps have to 
be symmetrized by the same set of operations. This step assumes that all symmetry-equivalent orientational 
domains are equally populated and that the coherence volume contains many of them, so that the measured 
map is the unweighted Laue average of the single-domain maps. Finally, to model the finite-Q range of 
the experimental data, the simulated 3D-$\Delta$PDF is convolved with a normalized isotropic 3D Gaussian 
kernel $k$: 
\begin{equation}
    \psi(x, y, z) = \frac{1}{(2\pi\sigma^2)^{3/2}}\exp\left(-\frac{x^2+y^2+z^2}{2\sigma^2}\right)
\end{equation}

\begin{equation}
    k(i, j, k) = \frac{\psi(i, j ,k)}{\sum_{u, v, w}\psi(u, v, w)}
\end{equation}
Here, $\sigma$ is the standard deviation. The continuous function is sampled at 
discrete integer coordinates $(i, j, k)$.

\subsection{Ensemble learning and rank-based aggregation}
Based on the characteristics of 3D-$\Delta$PDF maps, we formulated the problem as a multiclass 
classification task. A training dataset $\mathcal{D}$ contains $n$ independent and identically 
distributed (i.i.d.) data points $\mathcal{D}=\{x_{i}, y_{i}\}_{i=1}^{n}$. 
Here, $x_{i}\in\mathbb{R}^{d}$ represents the $d$-dimensional input feature and $y_{i}$ is the 
label associated with it. In our case, a data point is one 3D-$\Delta$PDF map. The label $y$ 
belongs to one of the $K$ classes of distortion types resulting from symmetry mode analysis, 
\textit{i.e.}, $y\in\{1,2,...,K\}$. The 3D CNN model was designed to model the probabilistic 
predictive distribution $p_{\theta}(y|x)$ over the labels of a given input $x$. Here, $\theta$ 
represents the parameters of the CNN. The standard softmax cross-entropy loss was chosen as the 
scoring rule to be optimized using the adaptive moment estimation (Adam) optimizer. More details 
about model training are described in the Supplemental Material. 

It is critical to quantify the predictive uncertainty when training neural network (NN) models for
practical applications, because training outcomes can be influenced by sources of randomness such as
weight initialization and data sampling. In addition, NNs often produce poorly calibrated,
overconfident predictions. The probability assigned to a predicted class does not always reflect the
true likelihood that the prediction is correct \cite{10.5555/3305381.3305518}. 

\begin{figure*}
    \centering
    \includegraphics[width=1\linewidth]{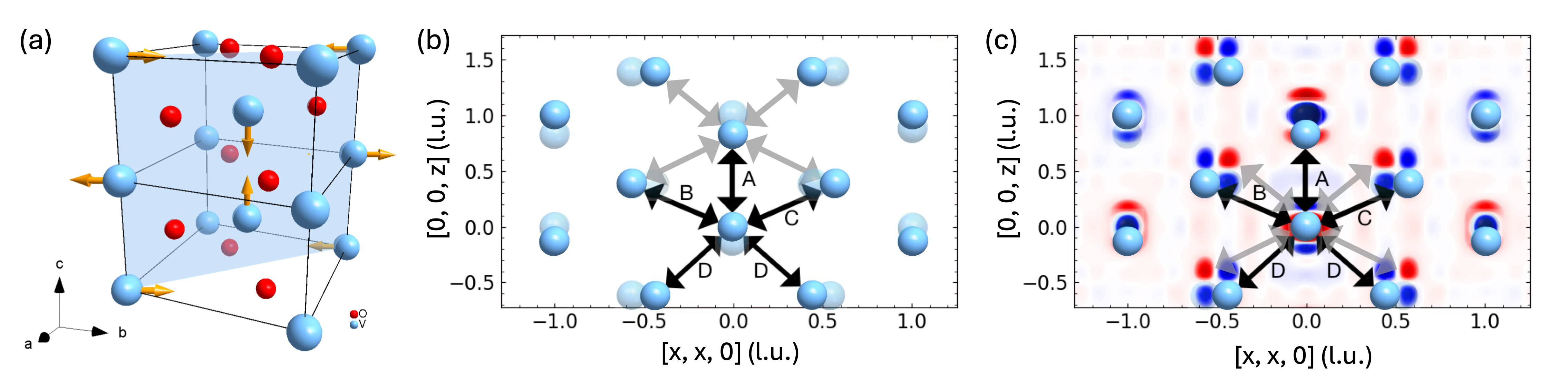}
    \caption{(a) The unit cell of rutile VO\textsubscript{2} with the cell doubled along the c axis. 
    The orange arrows indicate the vanadium displacements in the (110) plane driven by modes in the 
    $R_{1}^{-}$ irrep. (b) The vanadium sites in the (110) plane in the M2 phase. Half of the vanadium 
    atom dimerize and the other half buckle. The black and grey arrows indicate two sets of interatomic 
    vectors between atomic sites. (c) The 3D-$\Delta$PDF map of the (110) plane at $Z=0$. The peaks of 
    the map are at interatomic vectors connecting sites that are occupied with a greater probability 
    (red) or lesser probability (blue) than average. Representative interatomic vectors connecting occupied 
    sites are shown (A, B, C, D).}
    \label{fig:fig2}
\end{figure*}

\begin{figure*}
    \centering
    \includegraphics[width=1\linewidth]{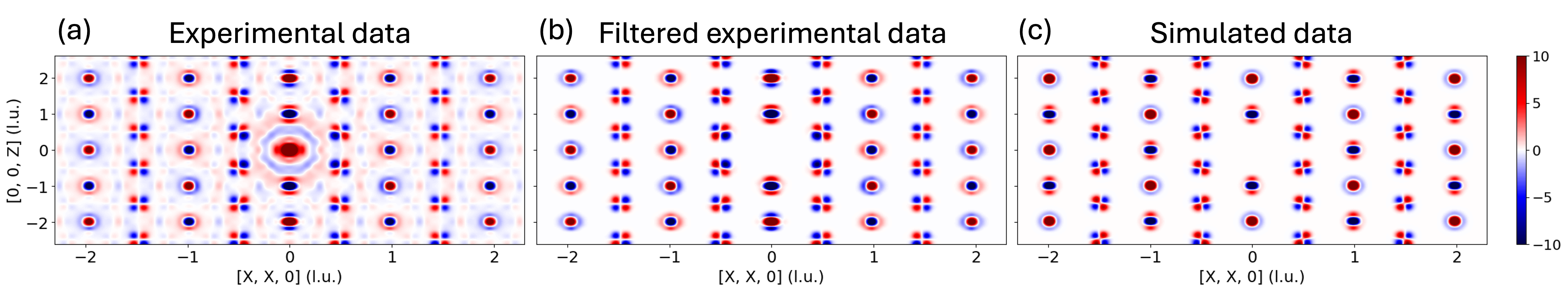}
    \caption{The $(110)$ plane at $Z=0$ of experimental and simulated 3D-$\Delta$PDF maps of the M2 phase. 
    (a) experimental 3D-$\Delta$PDF of V\textsubscript{0.81}Mo\textsubscript{0.19}O\textsubscript{2}. 
    (b) The same experimental data with background and all signals unrelated to the V-V pairs masked out. 
    (c) Simulated data that shows the V-V interatomic vectors in the M2 phase. The displacement amplitudes 
    were obtained by analyzing the long-range VO\textsubscript{2} M2 phase.}
    \label{fig:fig3}
\end{figure*}

To improve prediction robustness and quantify predictive uncertainty, we adopted the deep ensemble 
approach \cite{10.5555/3295222.3295387}, where $M$ CNN models are trained independently using 
the entire training dataset with different random initial parameters. This approach allows the $M$ 
CNN models to be trained in a distributed, parallel fashion, and results in $M$ sets of model 
parameters $\{\theta_m\}_{m=1}^{M}$. The ensemble is treated as a uniformly weighted mixture model 
and its prediction is the average of the predicted probabilities across the $M$ CNN models:
\begin{equation}
    p(y|x) = M^{-1}\sum_{m=1}^{M}p_{\theta_{m}}(y|x,\theta_{m})
\end{equation}
In addition to using the probabilities as an indication of the likelihood of potential structural models, 
we also introduce a Borda-count-type rank-based aggregation method\cite{TRUCHON200896} to combine the 
top 6 predictions from each model in the ensemble and generate a final recommendation list.

\section{Results}
MAPsymm has been tested in two case studies, using synchrotron x-ray data collected at the Advanced
Photon Source, which had been analyzed previously using more traditional methods
\cite{Davenport2021,Upreti2022}. These results allow us to benchmark the performance of our ML
approach. 

\begin{table}[!b]
\caption{\label{tab:table1}ML structural analysis results on experimental 3D-$\Delta$PDF of V\textsubscript{0.81}Mo\textsubscript{0.19}O\textsubscript{2}.}
\begin{ruledtabular}
\renewcommand{\arraystretch}{1.3}
\begin{tabular}{cccccccc}
\textrm{}&
\textrm{Top 1}&
\textrm{Top 2}&
\textrm{Top 3}&
\textrm{Top 4}&
\textrm{Top 5}&
\textrm{Top 6}&
\textrm{Total}\\
\colrule
struct. \#78 & 8 & 0 & 0 & 0 & 0 & 0 & 8\\
struct. \#85 & 0 & 3 & 3 & 2 & 0 & 0 & 8\\
struct. \#81 & 0 & 3 & 2 & 2 & 1 & 0 & 8\\
struct. \#95 & 0 & 2 & 3 & 2 & 0 & 1 & 8\\
struct. \#80 & 0 & 0 & 0 & 0 & 3 & 4 & 7\\
struct. \#93 & 0 & 0 & 0 & 1 & 2 & 0 & 3\\
struct. \#92 & 0 & 0 & 0 & 0 & 2 & 2 & 4\\
struct. \#84 & 0 & 0 & 0 & 1 & 0 & 1 & 2\\
\end{tabular}
\end{ruledtabular}
\end{table}

\subsection{Case study I: VO\textsubscript{2}}

\begin{table*}
\caption{\label{tab:table2}Detailed structural information of each predicted distorted structural 
model of VO\textsubscript{2}. Only irreps and corresponding OPDs that relate to vanadium atoms are listed.}
\begin{ruledtabular}
\renewcommand{\arraystretch}{1.8}
\begin{tabular}{cccccc}
\textrm{}&
\textrm{Irrep.}&
\textrm{Order parameter direction}&
\textrm{Transformation Matrix}&
\textrm{Origin shift}&
\textrm{Space group}\\
\colrule
struct. \#78 & $R_{1}^{-}$ 
             & $(a, -a; 0, 0)$ 
             & $\begin{pmatrix} 0 & 2 & 0 \\ 0 & 0 & 2 \\ 1 & 0 & 0 \end{pmatrix}$ & $(0, 0, \frac{1}{2})$ & $C2/m$\\
struct. \#85 & \makecell{$\Gamma_{2}^{-}$ \\ $\Gamma_{3}^{-}$ \\ $R_{1}^{-}$} 
             & \makecell{$(a)$ \\ $(a)$ \\ $(a, -a; 0, 0)$} 
             & $\begin{pmatrix} 0 & 2 & 0 \\ 0 & 0 & 2 \\ 1 & 0 & 0 \end{pmatrix}$ & $(0, 0, 0)$ & $C2$\\
struct. \#81 & \makecell{$\Gamma_{5}^{-}$ \\ $R_{1}^{-}$} 
             & \makecell{$(a, b)$ \\ $(a, a; 0, 0)$} 
             & $\begin{pmatrix} 0 & 2 & 0 \\ 0 & 0 & 2 \\ 1 & 0 & 0 \end{pmatrix}$ & $(0, 0, 0)$ & $Cm$\\
struct. \#95 & \makecell{$X_{2}$ \\ $R_{1}^{-}$ \\ $Z_3$ \\ $Z_4$} 
             & \makecell{$(a, a; 0, 0)$ \\ $(a, -a; 0, 0)$ \\ $(0, a)$ \\ $(0, a)$} 
             & $\begin{pmatrix} 1 & 0 & 0 \\ 0 & 0 & 2 \\ 0 & -2 & 0 \end{pmatrix}$ & $(0, -\frac{1}{2}, 0)$ & $P2_{1}/m$\\
struct. \#80 & $R_{1}^{-}$ 
             & $(0, a; 0, 0)$ 
             & $\begin{pmatrix} 0 & 1 & 1 \\ -1 & 0 & 0 \\ 0 & -1 & 1 \end{pmatrix}$ & $(0 ,\frac{1}{2}, 0)$ & $P2_{1}/c$\\
struct. \#93 & \makecell{$X_2$ \\ $R_{1}^{-}$ \\ $Z_1$ \\ $Z_2$} 
             & \makecell{$(a, a; 0, 0)$ \\ $(a, a; 0, 0)$ \\ $(0, a)$ \\ $(0, a)$} 
             & $\begin{pmatrix} 1 & 0 & 0 \\ 0 & 0 & 2 \\ 0 & -2 & 0 \end{pmatrix}$ & $(0 , -\frac{1}{2}, 0)$ & $P2/m$\\
struct. \#92 & \makecell{$X_1$ \\ $R_{1}^{-}$ \\ $Z_1$} 
             & \makecell{$(a, -a; 0, 0)$ \\ $(a, -a; 0, 0)$ \\ $(0, a)$} 
             & $\begin{pmatrix} 1 & 0 & 0 \\ 0 & 0 & 2 \\ 0 & -2 & 0 \end{pmatrix}$ & $(0 , -\frac{1}{2}, 0)$ & $P2/c$\\
struct. \#84 & $R_{1}^{-}$ 
             & $(a, b; 0, 0)$ 
             & $\begin{pmatrix} 1 & 0 & 0 \\ 0 & 1 & 1 \\ 0 & -1 & 1 \end{pmatrix}$ & $(0, \frac{1}{2}, 0)$ & $P\bar{1}$\\
\end{tabular}
\end{ruledtabular}
\end{table*}

As a first test case, the performance of our ML model was evaluated with the doped polymorphic oxide 
V\textsubscript{0.81}Mo\textsubscript{0.19}O\textsubscript{2}. Pure VO\textsubscript{2} undergoes an 
MIT near 340 K upon cooling, accompanied by a structural phase transition from a tetragonal rutile 
phase ($P4_{2}/mnm$) to the monoclinic M1 phase ($P2_{1}/c$) \cite{GOODENOUGH1971490, Rogers_1993}. 
Partially substituting vanadium with molybdenum suppresses the MIT to lower temperatures. High-resolution 
powder diffraction and electron diffraction analyses indicate the presence of short-range order of 
dimerized M-M bonds in the doped metallic phase, suggesting that the Peierls state and spin singlets exist 
on a local scale despite the material being metallic. However, conventional crystallographic analysis 
was not sufficient to provide detailed local structural information necessary to determine the character of the M-M 
pairs \cite{PhysRevB.79.245114}. Through a recent 3D-$\Delta$PDF study, a new ground state of
V\textsubscript{1-x}Mo\textsubscript{x}O\textsubscript{2} at x = 0.19 was determined to
be the 2D-M2 phase ($C2/m$) \cite{Davenport2021}, where only half the vanadium ions dimerize 
\cite{pouget1974dimerization}. This result is shown in Figure~\ref{fig:fig2}. To evaluate the performance, 
we trained ML models to predict the local structure from the experimental 3D-$\Delta$PDF and compared 
the ML output with the published solution.

To prepare the training dataset, the subgroup tree feature in ISODISTORT was used to generate a
comprehensive list of distinct intermediate subgroups that lie between the parent rutile-phase
symmetry ($P4_{2}/mnm$) and the base $P1$ subgroup. A total of 101 classes of distortion models were
identified, and 400 3D-$\Delta$PDFs were simulated for each class using different displacement
amplitudes (40,400 samples in total). The dataset was split into 80\% for training, 10\% for testing, 
and 10\% for probability calibration. In our simulations, the 3D-$\Delta$PDFs contain only the 
V-V interatomic pairs because other signals in the experimental data were too weak to be used to 
identify meaningful structural information. As an example of the simulation, Figure~\ref{fig:fig3} 
presents the $(110)$ plane of the simulated 3D-$\Delta$PDF (Figure~\ref{fig:fig3} (c)) for the 
long-range M2 structure in comparison with the experimental data (Figure~\ref{fig:fig3} (a) and (b)). 
The simulated pattern and the experimental data differ slightly, because the displacement amplitudes 
are extracted from the long-range M2 structure and do not necessarily represent the true short-range 
M2 structure. This dataset was used to train an ensemble that contains $M=8$ CNN models to identify 
the distortion type from experimental data. A detailed discussion of the training results obtained 
using this simulated data is provided in the Supplemental Material.

The experimental data was used to evaluate the trained models' performance. Prior to use as
input to the model, the experimental data was first cropped to cover the same r range as the
simulation. Next, the signals associated with oxygen and the background were removed from the
map using a binary mask, such that only signals from the V-V
pairs were retained. Finally, the map was standardized using z-score normalization and resampled
to 64$\times$128$\times$128. The $(110)$ plane of input maps without and
with signal filtering are shown in Figure~\ref{fig:fig3}(a) and Figure~\ref{fig:fig3}(b)
respectively. We then took the six most probable predictions from each model and performed
statistical analysis as described in the Supplemental Material. The results are tabulated in
Table~\ref{tab:table1}. In the table, the structural models are arranged from top to bottom in
descending order of the Borda-count ranking score defined in the Supplemental Material. 
The frequency that each structural model appears at each rank, and the total counts in the top 6 
predictions of each distortion model are also tabulated. As can be seen, structure \#78 is 
the top-1 prediction of all eight models and it is the distorted structural model that matches the 
previously identified M2 phase. Moreover, every structural model in Table~\ref{tab:table1} contains the 
$R_1^-$ irrep (Table~\ref{tab:table2}). The classifier's uncertainty is confined to a group-theoretically 
coherent neighborhood of the correct answer rather than scattered over the 101 classes. This outcome 
demonstrates that our proposed approach is capable of identifying short-range correlations from 
experimental 3D-$\Delta$PDF maps.

In addition to the most probable structural model, we also examined the less probable structural
models listed in Table~\ref{tab:table1}. The vanadium-related irreps,
corresponding order parameter directions (OPDs), transformation matrices from the parent lattice, the
origin shifts and space groups of each structure are summarized in Table~\ref{tab:table2}. Although
some have different OPDs or transformation matrices, all listed structures include the $R_{1}^{-}$
irrep. The primary order parameter that drives the distortion related to the M2 phase is $R_{1}^{-}$
with OPD $(a, -a; 0, 0)$, which appears in structure models \#78 (M2 phase), \#85, \#95 and \#92.
Structures \#85, \#95, \#92 contain additional irreps, which means the parameter space of structure
\#78 is a subspace of the parameter space of these structure models. Structures \#84 and \#78 are
equivalent if $\lvert a \rvert = \lvert b \rvert$ and they are equivalent to structure \#80 if
either $\lvert a \rvert$ or $\lvert b \rvert$ equals 0. Symmetrization of the simulated
3D-$\Delta$PDF maps using the parent structure Laue symmetry ($4/mmm$) may reduce the difference
further. Therefore, it is completely reasonable for the ML model to classify the experimental
data into these other classes. As a comparison, Davenport \textit{et al.}\ carried out a comprehensive 
conventional crystallographic analysis on Mo doped VO\textsubscript{2} at higher Mo doping level 
(50 - 60\%) using symmetry modes \cite{Davenport2020}. Although different doping levels may
affect the short-range order, this comparison reveals some similarities between conventional and ML
analyses. It is intriguing to observe that the structures proposed by conventional analysis largely overlap
with those identified by our ML model. For example, \#78 corresponds to P1 in Ref. \citenum{Davenport2020}, 
\#80 to P4, \#84 to C2. Moreover, the ML model identified a few more plausible options that were not 
discussed in the conventional analysis (\#85, \#81, \#95, \#93, \#92). Note that, because of the representation 
basis chosen for symmetry mode analysis, six structure models discussed in Ref. \citenum{Davenport2020} 
were not included in our training set (P3, P5, C1, C3, C8 and 4D1).

\subsection{Case study II: Sr\textsubscript{3}Rh\textsubscript{4}Sn\textsubscript{13}}

\begin{figure}
    \centering
    \includegraphics[width=1\linewidth]{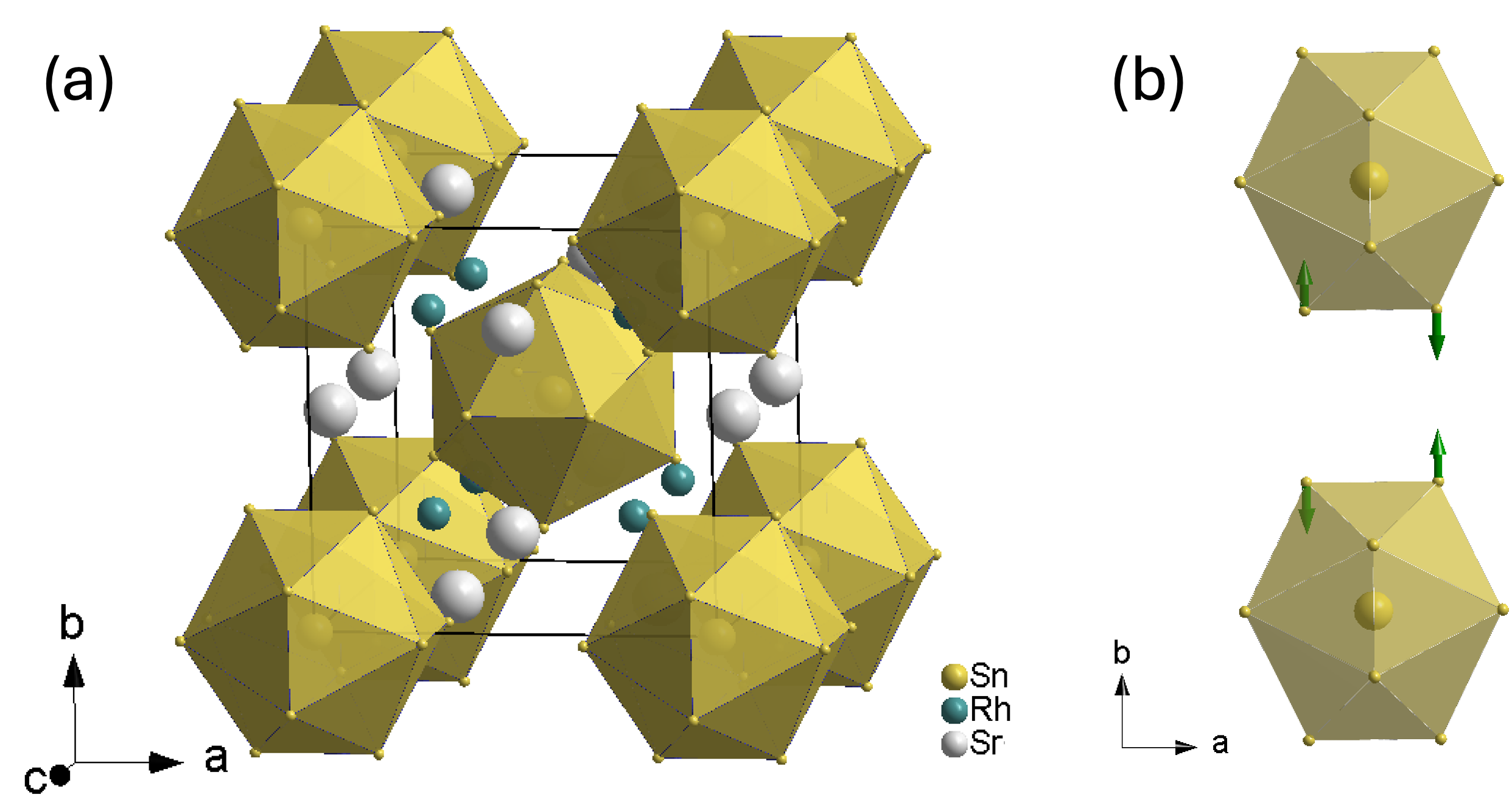}
    \caption{(a) The high-temperature cubic phase Sr\textsubscript{3}Rh\textsubscript{4}Sn\textsubscript{13}. 
    (b) Illustration of neighboring tin icosahedra counter-rotating, driven by modes in the $M_{2}^{-}$ irrep below the transition. }
    \label{fig:fig4}
\end{figure}

\begin{figure*}
    \centering
    \includegraphics[width=1\linewidth]{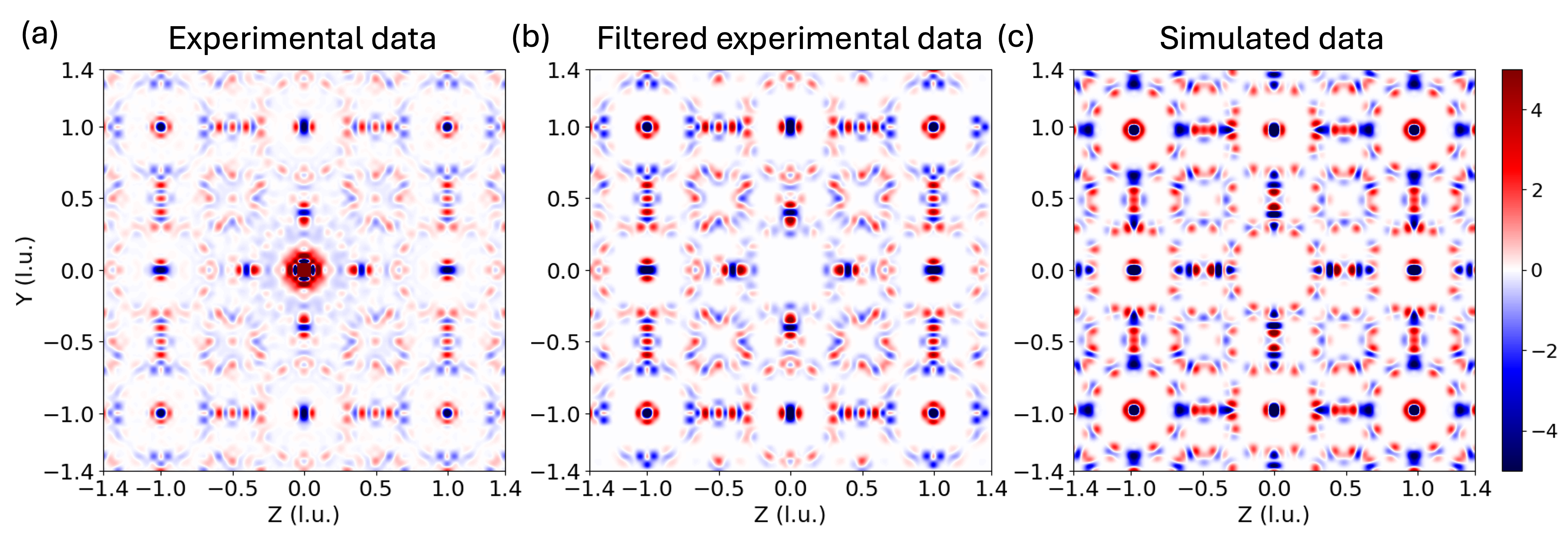}
    \caption{Comparison of the experimental and simulated 3D-$\Delta$PDF of 
    Sr\textsubscript{3}Rh\textsubscript{4}Sn\textsubscript{13} in the $(0YZ)$ plane. 
    (a) The experimental data at 30 K. (b) The same experimental data after applying a 
    filter to keep only signals near the Sn-Sn pairs positions. (c) Simulated data for the target 
    distortion type. Only Sn atoms in the structure were included to generate the map.}
    \label{fig:fig5}
\end{figure*}

\begin{table*}
\caption{\label{tab:table3}Structural analysis results on experimental 3D-$\Delta$PDF of 
    Sr\textsubscript{3}Rh\textsubscript{4}Sn\textsubscript{13} from the ensemble model.}
\begin{ruledtabular}
\renewcommand{\arraystretch}{1.3}
\begin{tabular}{cccccccccc}
\textrm{}&
\textrm{Top 1}&
\textrm{Top 2}&
\textrm{Top 3}&
\textrm{Top 4}&
\textrm{Top 5}&
\textrm{Top 6}&
\textrm{Space Group}&
\textrm{Irreps}&
\textrm{Total}\\
\colrule
struct. \#177 & 8 & 0 & 0 & 0 & 0 & 0 & $I\bar{4}3d$ & $M_{2}^{-}$ & 8\\
struct. \#183 & 0 & 8 & 0 & 0 & 0 & 0 & $I\bar{4}3d$ & $M_{3}^{-}$ & 8\\
struct. \#141 & 0 & 0 & 4 & 4 & 0 & 0 & $I4_1/acd$ & $M_{1}^{+}$ & 8\\
struct. \#144 & 0 & 0 & 1 & 1 & 2 & 4 & $I4_1/acd$ & $M_{2}^{+}$ & 8\\
struct. \#197 & 0 & 0 & 1 & 3 & 0 & 1 & $I4_1/acd$ & $M_{5}^{-}$ & 5\\
struct. \#155 & 0 & 0 & 1 & 0 & 4 & 1 & $I4_1/amd$ & $M_{5}^{+}$ & 6\\
struct. \#145 & 0 & 0 & 1 & 0 & 2 & 1 & $Ia\bar{3}$ & $M_{2}^{+}$ & 4\\
struct. \#176 & 0 & 0 & 0 & 0 & 0 & 1 & $I4_1/amd$ & $M_{2}^{-}$ & 1\\
\end{tabular}
\end{ruledtabular}
\end{table*}

To demonstrate the generalizability of our ML model and to show the method can be extended to study 
phase transitions beyond displacive ones, the quasi-skutterudite compound 
Sr\textsubscript{3}Rh\textsubscript{4}Sn\textsubscript{13} was chosen as a second test case.
Compared with the VO\textsubscript{2} case, Sr\textsubscript{3}Rh\textsubscript{4}Sn\textsubscript{13} 
has a larger and more complex parent structure, which leads to a more complex 3D-$\Delta$PDF map. This 
material undergoes a second-order structural phase transition from a simple cubic structure 
($Pm\bar{3}n$) to a body centered cubic phase ($I\bar{4}3d$). This is primarily driven by the modes 
belonging to the $M_{2}^{-}$ irrep \cite{PhysRevLett.114.097002}, in which the neighboring tin icosahedra 
counter-rotate (Figure~\ref{fig:fig4}). The phase transition is accompanied by the formation of a 
2$\times$2$\times$2 supercell. A previous 3D-$\Delta$PDF study revealed the nature of this phase transition 
is order-disorder type instead of displacive type \cite{Upreti2022}. 

In a previous ML study focusing on diffuse scattering of the same dataset, it was determined that all
the additional superlattice peaks that emerged below the structural phase transition temperature 
T\textsubscript{s} can be indexed by a wave vector of $(\frac{1}{2} \frac{1}{2} 0)$ and its symmetry
equivalent counterparts \cite{doi:10.1073/pnas.2109665119}, which correspond to special \textit{k} points in
the Brillouin zone. Therefore, method one of ISODISTORT (search over all special \textit{k} points) was used
with the structure of the Sr\textsubscript{3}Rh\textsubscript{4}Sn\textsubscript{13} (space group: 
$Pm\bar{3}n$) as the high-symmetry parent input to generate distorted structural models related to all 
special \textit{k} points, except $k=(0, 0, 0)$, which resulted in 190 distortion classes. We 
sampled 600 sets of displacement amplitudes for each class and the training dataset comprises 114,000 
simulated 3D-$\Delta$PDF maps. In this phase transition, the structural distortion from the parent 
phase are mainly driven by the $A'_1$ and $A'_2$ modes in the $M_2^-$ irrep which produce Sn  
displacements \cite{PhysRevLett.114.097002}. This suggests that 3D-$\Delta$PDF features associated with Sn-Sn 
pairs alone should be sufficient for identifying the symmetry of the local correlations. 
Figure~\ref{fig:fig5} shows the experimental 3D-$\Delta$PDF, the same 3D-$\Delta$PDF 
with signals away from the Sn-Sn interatomic vectors filtered out, and the simulated 3D-$\Delta$PDF 
from the previously-published structure. The close qualitative agreement between the simulated and 
filtered experimental 3D-$\Delta$PDFs further supports the idea that the Sn substructure alone 
is sufficient for identifying the local symmetry, probably because the Sr and Rh displacements are too small to be resolved. Therefore, only Sn atoms in the structural models 
were included when generating the training data. In addition, not including the Sr and Rh atoms 
in the simulation can substantially decrease the simulation time. The more complex case, where 
multiple atomic species are included to generate training data will be explored in future work. 
The details of the model training using the simulated dataset are discussed in the Supplemental Material. 

As in the VO\textsubscript{2} case, the experimental 3D-$\Delta$PDF was preprocessed before classification by 
the model. The data was cropped to the simulated $r$-range, a binary mask removed the majority Sr, Rh, 
and background signals before z-score standardization and resampling to $128\times128\times128$. Similar 
to the VO\textsubscript{2} case, the distorted structural model was not derived from diffuse scattering 
analysis, which reflects short-range order, but rather from an analogous long-range structure. Therefore, 
the simulated 3D-$\Delta$PDF map appears to differ slightly from the experimental data. The structural 
analysis results on the filtered experimental data is given in Table~\ref{tab:table3} and the top 6 
predictions from the ensemble average are given in Table S7. The space group and primary irreps of
each predicted distortion model are also listed in the table. More information on each structural
model, including all Sn related irreps, OPD, transformation matrix, and origin shift can be found
in Table S8. Structural model \#177 is the most probable prediction, which matches the prior
conventional analysis, and it is the only structural model that has the $M_{2}^{-}$ irrep in the top 6 
predictions as shown in Table S7. With this case study, we further demonstrate that 
short-range correlated structural models can be derived solely from 3D-$\Delta$PDF maps without 
too much prior knowledge. 

\section{Discussion}

Structure determination is a non-trivial task usually accompanied by uncertainty in determining
the final solution, since many structures can produce highly similar diffraction patterns and PDFs.
In many cases, subtle differences in the pattern can be further obscured by experimental artifacts,
finite instrumental resolution and sample imperfections, as has been discussed in many
conventional crystallographic studies \cite{Davenport2020, PhysRevResearch.4.033187, Toby_2006, 
doi:10.1021/acs.chemmater.0c03190}. The experimental data quality limits the 
confidence in the proposed structural model. Therefore, data analyses should account 
for this uncertainty by presenting a set of plausible solutions. The key strength of the MAPsymm workflow 
lies in its physics-guided synthetic data generation and in returning a ranked shortlist of 
symmetry-allowed candidates rather than a point answer, which approximates the analytical steps used 
in human decision making.

Background noise in the experimental data is one source that contributes to the uncertainty in structure 
determination. It also substantially affects prediction outcomes in our approach, because the models are trained 
on noise-free data. Model performance depends on how closely the training data represent the experimental 
data. Greater similarity is generally expected to yield more accurate predictions. To achieve more accurate 
predictions, we filtered out signals from experimental data that were not considered when creating the training 
data (\textit{e.g.}, background, signals from atoms with reduced displacements) from the experimental data. 
As an alternative, we have investigated how the addition of Gaussian noise $\mathcal{N}(0, \sigma_n^2)$ 
to the clean training data affects the prediction outcome. Gaussian noise is used as a straightforward 
and fast option to simulate noise in the experimental data. We expect that the model trained with 
this noisy dataset would allow unfiltered experimental data to be used directly as input and achieve 
accurate prediction outcome. This approach worked well for the VO\textsubscript{2} case. Models trained 
on noisy simulated data correctly identified structure \#78 as the most probable local structure in 
VO\textsubscript{2}, and the less probable probable structures remain reasonable fits to the filtered 
experimental data (see Table S9). However, the predictions for unfiltered experimental 3D-$\Delta$PDF of 
Sr\textsubscript{3}Rh\textsubscript{4}Sn\textsubscript{13} appear to be more random. One possible explanation 
is that the noise in the Sr\textsubscript{3}Rh\textsubscript{4}Sn\textsubscript{13} data is dominated by 
structured noise from other elements (Sr and Rh) rather than simple white noise. In contrast, in the 
experimental 3D-$\Delta$PDF for VO\textsubscript{2}, the oxygen signal magnitude is comparable to the 
background noise level and can barely be distinguished from the background. Therefore, the noise can 
be reasonably approximated by a simple Gaussian noise model without considering signals from oxygen. 

\begin{figure*}[htbp]
    \centering
    \includegraphics[width=1\linewidth]{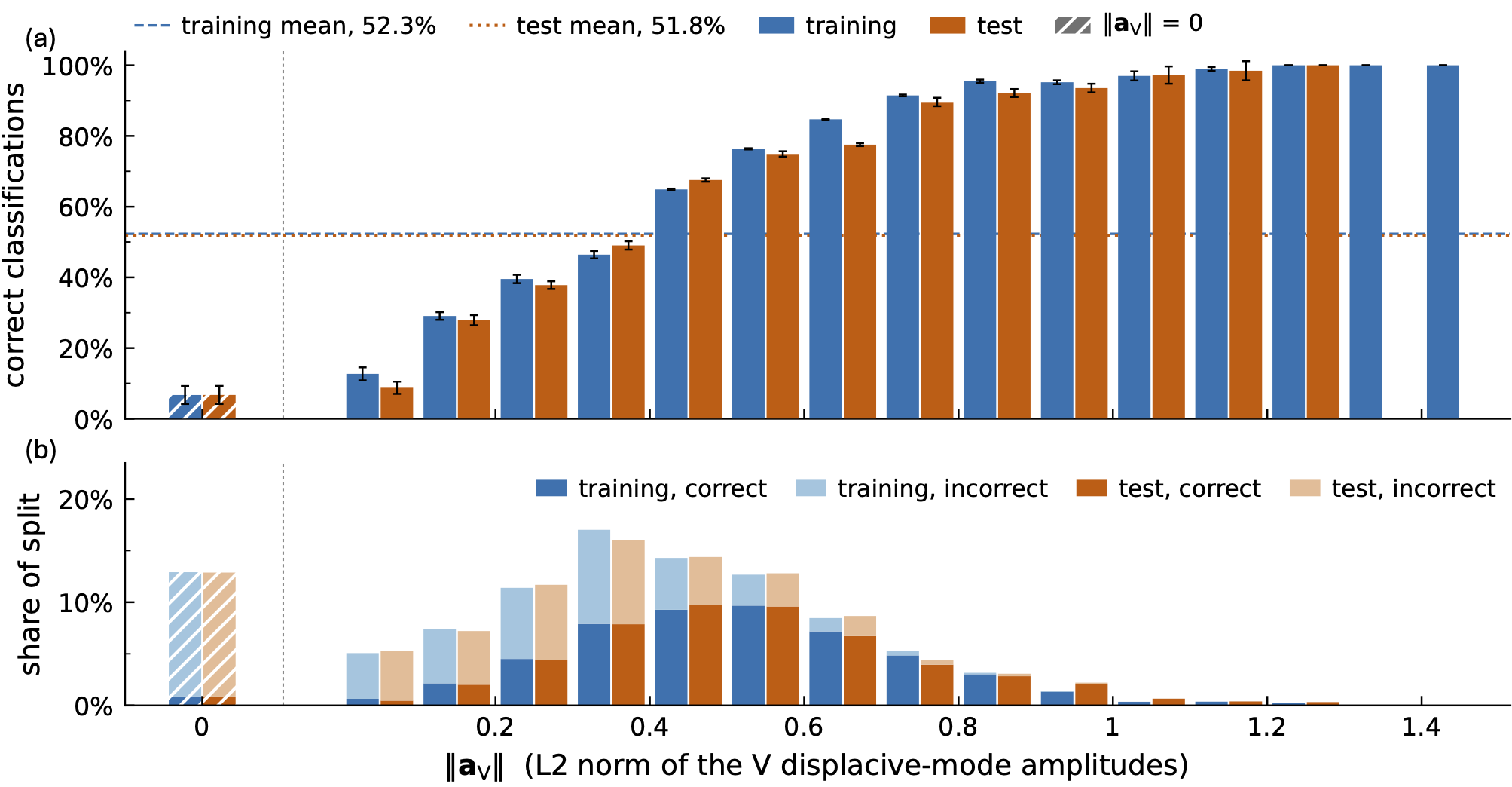}
    \caption{Model classification accuracy on the simulated VO\textsubscript{2} dataset as a function 
    of the distortion amplitude, with only the V displacements included in the amplitude ($\mathbf{a}_V$). 
    (a) Fraction of correctly classified patterns in bins of $\|\mathbf{a}_V\|$ of width 0.1, for 
    the training (blue) and test (orange) splits. Bars are pooled over eight independently trained 
    runs (258,560 training and 32,320 test predictions in total) and error bars give $\pm$1 standard 
    deviation of the eight per-run accuracies within each bin. The hatched bars to the left of the 
    axis break hold the $\|\mathbf{a}_V\|$ = 0 structures, in which V is not displaced (n = 33,376 
    training, 4,160 test); these are classified correctly only $+$ 6.7\% of the time in both splits. 
    Dashed and dotted horizontal lines mark the split-averaged accuracies, 52.3\% and 51.8\%. (b) 
    Distribution of the L2 norm of the V displacive-mode amplitudes. Share of each split's predictions 
    falling in each bin, divided into correctly (saturated) and incorrectly (pale) classified patterns. 
    Shares rather than counts are plotted because the test split is eight times smaller.}
    \label{fig:fig6}
\end{figure*}

For a given input 3D-$\Delta$PDF, our ML model produces a probability distribution over the
possible classes. As briefly mentioned in the Methods section, NN models are often poorly calibrated and
tend to be overconfident in their predictions \cite{10.5555/3295222.3295387, 10.5555/3305381.3305518}. 
Thus, these probabilities should not be regarded as true correctness likelihoods or used as measures 
of uncertainty. To illustrate this point, we use the predictions for the VO\textsubscript{2} case as 
an example. Although the second most probable prediction represents a plausible solution, its predicted 
probability is substantially lower than that of the most probable prediction (7.24\% versus 79.81\%). 
See Table S4 for the top 6 predictions from the ensemble average and the corresponding softmax 
probabilities for each structural model. Temperature scaling has been shown to be 
an effective way to calibrate multiclass classification models \cite{10.5555/3305381.3305518}. 
However, it has a negligible effect on calibrating our model predictive probabilities. The calibration 
factors obtained are typically between 0.98 and 1.005 for our ML model. 

To obtain a ranking less sensitive to a single training run, we employed the ensemble approach. 
A similar idea has been adopted in training a ML model to analyze powder diffraction data
\cite{maffettone2021crystallography}, where 50 ensemble members were trained to generate a probability
distribution of the potential phases. Increasing the total number of ensemble members will certainly
result in a more stable distribution. It was observed in our training that different training
parameter choices (\textit{e.g.}, batch size, data sampling) slightly changed the output
distribution. However, unlike 1D powder data, training 50 ensemble members would be too expensive in our
case. Across all the tests we ran, the most probable prediction always remained constant. Other
structural models appearing among the top 6 predictions were from a small subset of
the full set of classes. We therefore regard the eight-member ranking as a stable summary of the 
model's output. 

In addition to the uncertainty arising from similarities among different distortion types, 
another source of uncertainty in structural model prediction is the magnitude of the displacement 
amplitudes. As these amplitudes decrease, the differences among the corresponding 3D-$\Delta$PDF maps 
become less pronounced, increasing the uncertainty in distinguishing among the structural models. In 
the limiting case of zero displacement amplitude, all distortion models converge to the parent-phase 
structure and therefore produce identical 3D-$\Delta$PDF maps. To quantify this uncertainty and examine 
how prediction confidence correlates with displacement magnitude, we examined the 
fraction of correctly classified patterns and the correct and incorrect predictions as a function 
of the L2 norm of the displacement amplitudes, as shown in Figure~\ref{fig:fig6}. The
classification accuracy of the VO\textsubscript{2} (without oxygen) dataset is strongly dependent on 
the magnitude of the distortion. Accuracy rises monotonically from 12.7\% in the lowest populated 
bin to above 90\% for $\|\mathbf{a}_V\| \gtrsim 0.75$ and saturates at essentially 100\% above 
$\approx$ 1.1, crossing the 50\% mark near $\|\mathbf{a}_V\| \approx 0.45$. Including the O displacements 
in the amplitude (Figure S7) shifts the whole curve upward — the lowest bins already exceed 55\% — 
and raises the split-averaged accuracy from 52.3\% to 85.0\%, confirming that the O sublattice carries 
a substantial part of the symmetry-breaking signal. The Sr\textsubscript{3}Rh\textsubscript{4}Sn\textsubscript{13} 
data behaves qualitatively differently (Figure S8). Accuracy is near 90\% in the lowest bins and 
stays roughly flat across the populated range rather than rising. At large $\|\mathbf{a}_{Sn}\|$, 
the accuracy falls to $\approx$ 55\% near $\|\mathbf{a}_{Sn}\| \approx 3.5$, 
partially recovers, and then settles onto an exact 50\% plateau for $\|\mathbf{a}_{Sn}\|\gtrsim 5.4$. 
This anomaly is not an amplitude effect but a composition effect. 
Both regions are populated by only two of the 190 parent structures, one classified correctly essentially 
always and the other essentially never, which in equal numbers average to 50\%. Overall, the difference 
in results suggests the primary source of uncertainty comes from the similarity between structural models. 
When structural models are less similar, the magnitude of the displacement amplitude has negligible 
effect on the predictive uncertainty.

As a baseline, we compared our approach with a simple pattern matching method based on the 
Pearson correlation coefficient (PCC). The highest PCC values between the filtered experimental 
data and all the simulated data were 0.44 for VO\textsubscript{2} and 0.08 for 
Sr\textsubscript{3}Rh\textsubscript{4}Sn\textsubscript{13}, and more details can be found in Figure S9.  
In each case, the best-matching structure corresponded to the expected phase: structural model \#78 
for VO\textsubscript{2} and structural model \#177 for Sr\textsubscript{3}Rh\textsubscript{4}Sn\textsubscript{13}. 
Although it identified the same expected phases, PCC-based pattern matching required 22 minutes to classify a 
single VO\textsubscript{2} dataset and 102 minutes to analyze a single 
Sr\textsubscript{3}Rh\textsubscript{4}Sn\textsubscript{13} dataset. By comparison, once the training 
set for a given parent structure has been generated, the trained ensemble can classify a new 
experimental map within seconds. The computational cost of training is incurred only once for each 
parent structure and is subsequently amortized across all measured samples. These results suggest that our approach 
could substantially accelerate the structure solution process. Note that the absolute number 
of the highest PCC value for Sr\textsubscript{3}Rh\textsubscript{4}Sn\textsubscript{13} remains 
low and indicates essentially no correlation. Although an analysis of the PCC values over the full dataset 
shows that one distortion type wins consistently with some statistical significances, a top score 
this size (0.0766) is expected even when nothing matches.

\section{Conclusion}
Structural diffuse scattering is difficult to model in reciprocal space, typically requiring 
deep expert knowledge and extensive modeling. In this report, we have demonstrated that physical models 
can be determined much more easily with machine learning in real space without significant human 
intervention. MAPsymm, a physics-informed machine learning workflow has been designed to analyze 
3D-$\Delta$PDF maps, identify short-range correlations and determine the corresponding order 
parameters. The ML model performance was evaluated using two materials by comparing its predictions 
with previously published structure solutions and by analyzing the prediction uncertainty. 
In both cases, the models’ top-ranked predictions agreed closely with the prior analyses. 
In the VO\textsubscript{2} case, lower-ranked predictions also represented plausible structural 
solutions that would warrant consideration in a conventional analysis workflow.

MAPsymm demonstrates the potential for incorporating physics-based constraints into the ML determination
of structural models from x-ray and neutron scattering. This approach can be readily extended to a 
broader range problems in which crystallographic symmetry has a profound influence on physical properties
and experimental results. Compared with conventional analysis, this approach is more user-friendly and  
requires minimal input, such as selecting a parent structure and defining the ISODISTORT parameters 
for symmetry mode analysis. In addition, once the ensemble is trained for a given parent structure, 
it classifies a new experimental map within seconds. The approach thus also holds promise for 
accelerating the structure solution process.

\section*{{Data and code availability}}
{The MAPsymm package and example code is available at [repository URL / DOI]. The raw single-crystal diffuse 
scattering data is available from corresponding author on reasonable request.}

\begin{acknowledgments}
We are grateful for discussions with Branton Campbell, Dayton Kizzire, Jared Allred and Michael Norman. 
Work at Argonne was supported by the U.S. Department of Energy, Office of Science, Basic Energy Sciences, 
Materials Sciences and Engineering Division. This research used resources of the Argonne Leadership 
Computing Facility, which is a U.S. Department of Energy Office of Science User Facility operated under 
contract DE-AC02-06CH11357.

\end{acknowledgments}

\bibliography{mapsymm}

@article{Osborn2025,
  title={Diffuse scattering from correlated electron systems},
  author={Osborn, Raymond and Pelc, Damjan and Krogstad, Matthew J and Rosenkranz, Stephan and Greven, Martin},
  journal={Science Advances},
  volume={11},
  number={7},
  pages={eadt7770},
  year={2025},
  publisher={American Association for the Advancement of Science}
}

@article{Osborn2023,
  title={Mapping structural correlations in real space},
  author={Osborn, Ray},
  journal={Structural Science},
  volume={79},
  number={2},
  pages={99--100},
  year={2023},
  publisher={International Union of Crystallography}
}

@article{imada1998metal,
  title={Metal-insulator transitions},
  author={Imada, Masatoshi and Fujimori, Atsushi and Tokura, Yoshinori},
  journal={Reviews of modern physics},
  volume={70},
  number={4},
  pages={1039},
  year={1998},
  publisher={APS}
}

@book{gruner2018density,
  title={\upshape Density waves in solids},
  author={Gruner, George},
  year={2018},
  publisher={CRC press}
}

@article{billinge2004atomic,
  title={The atomic pair distribution function: past and present},
  author={Billinge, Simon J L},
  journal={Zeitschrift f{\"u}r Kristallographie-Crystalline Materials},
  volume={219},
  number={3},
  pages={117--121},
  year={2004},
  publisher={De Gruyter Oldenbourg}
}

@article{billinge2004beyond,
  title={Beyond crystallography: the study of disorder, nanocrystallinity and crystallographically challenged materials with pair distribution functions},
  author={Billinge, Simon J L and Kanatzidis, Mercouri G},
  journal={Chemical communications},
  number={7},
  pages={749--760},
  year={2004},
  publisher={Royal Society of Chemistry}
}

@book{egami2012underneath,
  title={{\upshape Underneath the Bragg peaks: structural analysis of complex materials}},
  author={Egami, Takeshi and Billinge, Simon J L},
  volume={16},
  year={2012},
  publisher={Newnes}
}

@article{keen2020total,
  title={Total scattering and the pair distribution function in crystallography},
  author={Keen, David A},
  journal={Crystallography Reviews},
  volume={26},
  number={3},
  pages={143--201},
  year={2020},
  publisher={Taylor \& Francis}
}

@article{weber2012three,
  title={The three-dimensional pair distribution function analysis of disordered single crystals: basic concepts},
  author={Weber, Thomas and Simonov, Arkadiy},
  journal={Zeitschrift f{\"u}r Kristallographie},
  volume={227},
  number={5},
  pages={238--247},
  year={2012},
  publisher={Akademische Verlagsgesellschaft}
}

@article{Schmidt:ra5126,
  author = "Schmidt, Ella Mara and Neder, Reinhard B. and Martin, James D. and Minelli, Arianna and Lem{\'{e}}e, Marie-H{\'{e}}l{\`{e}}ne and Goodwin, Andrew L.",
  title = "{Direct interpretation of the X-ray and neutron three-dimensional difference pair distribution functions (3D-{$\Delta$}PDFs) of yttria-stabilized zirconia}",
  journal = "Acta Crystallographica Section B",
  year = "2023",
  volume = "79",
  number = "2",
  pages = "138--147",
  month = "Apr",
  doi = {10.1107/S205252062300121X},
  url = {https://doi.org/10.1107/S205252062300121X},
}

@article{krogstad2018relation,
  title={The relation of local order to material properties in relaxor ferroelectrics},
  author={Krogstad, M J and Gehring, Peter M and Rosenkranz, Stephan and Osborn, Raymond and Ye, Feng and Liu, Yaohua and Ruff, Jacob P C and Chen, Wenzhi and Wozniak, Justin M and Luo, Haosu and Chmaissem, O and Ye, Z G and Phelan, D},
  journal={Nature Materials},
  volume={17},
  number={8},
  pages={718--724},
  year={2018},
  publisher={Nature Publishing Group UK London}
}

@article{PhysRevResearch.4.033187,
  title = {Local structure and its implications for the relaxor ferroelectric $\mathrm{Cd}_{2}\mathrm{Nb}_{2}\mathrm{O}_{7}$},
  author = {Hickox-Young, Daniel and Laurita, Geneva and Meier, Quintin N. and Olds, Daniel and Spaldin, Nicola A. and Norman, Michael R. and Rondinelli, James M.},
  journal = {Phys. Rev. Res.},
  volume = {4},
  issue = {3},
  pages = {033187},
  numpages = {9},
  year = {2022},
  month = {Sep},
  publisher = {American Physical Society},
  doi = {10.1103/PhysRevResearch.4.033187},
  url = {https://link.aps.org/doi/10.1103/PhysRevResearch.4.033187}
}

@article{eremenko2025emergent,
  title={Emergent topological polarization textures in relaxor ferroelectrics},
  author={Eremenko, Maksim and Krayzman, Victor and Gorfman, Semen and Bosak, Alexei and Playford, Helen Y and Chater, Philip A and Ravel, Bruce and Laws, William J and Ye, Feng and Minelli, Arianna and Wang, Bixia and Ye, Zuoguang and Tucker, Matthew G. and Levin, Igor},
  journal={Nature Communications},
  volume={16},
  number={1},
  pages={7531},
  year={2025},
  publisher={Nature Publishing Group UK London}
}

@article{lanigan2021two,
  title={Two-dimensional overdamped fluctuations of the soft perovskite lattice in $\mathrm{Cs}\mathrm{Pb}\mathrm{Br}_{3}$},
  author={Lanigan-Atkins, Tyson and He, Xing and Krogstad, M J and Pajerowski, D M and Abernathy, Douglas L and Xu, Guangyong NMN and Xu, Zhijun and Chung, D-Y and Kanatzidis, MG and Rosenkranz, Stephan and Osborn, R and Delaire, O},
  journal={Nature Materials},
  volume={20},
  number={7},
  pages={977--983},
  year={2021},
  publisher={Nature Publishing Group UK London}
}

@article{https://doi.org/10.1002/adma.202001069,
  author = {Straus, Daniel B. and Guo, Shu and Abeykoon, AM Milinda and Cava, Robert J.},
  title = {Understanding the Instability of the Halide Perovskite $\mathrm{Cs}\mathrm{Pb}\mathrm{I}_{3}$ through Temperature-Dependent Structural Analysis},
  journal = {Advanced Materials},
  volume = {32},
  number = {32},
  pages = {2001069},
  doi = {https://doi.org/10.1002/adma.202001069},
  url = {https://advanced.onlinelibrary.wiley.com/doi/abs/10.1002/adma.202001069},
  year = {2020}
}

@article{celeste2025total,
  title={Total X-ray scattering and big-box modeling of pressure-induced local disorder and partial amorphization in $\mathrm{Cs}\mathrm{Pb}\mathrm{Br}_{3}$},
  author={Celeste, Anna and Girdzis, Samuel P and Cladek, Bernadette R and Deschene, Christina R and Wolf, Nathan R and Chapman, Karena W and Karunadasa, Hemamala I and Tucker, Matthew G and Mao, Wendy L and Lin, Yu},
  journal={Nature Communications},
  volume={16},
  number={1},
  pages={7631},
  year={2025},
  publisher={Nature Publishing Group UK London}
}

@article{keimer2015quantum,
  title={From quantum matter to high-temperature superconductivity in copper oxides},
  author={Keimer, Bernhard and Kivelson, Steven A and Norman, Michael R and Uchida, Shinichi and Zaanen, J},
  journal={Nature},
  volume={518},
  number={7538},
  pages={179--186},
  year={2015},
  publisher={Nature Publishing Group UK London}
}

@article{Tokura_2006,
  doi = {10.1088/0034-4885/69/3/R06},
  url = {https://doi.org/10.1088/0034-4885/69/3/R06},
  year = {2006},
  month = {feb},
  publisher = {},
  volume = {69},
  number = {3},
  pages = {797},
  author = {Tokura, Y},
  title = {Critical features of colossal magnetoresistive manganites},
  journal = {Reports on Progress in Physics},
}

@article{PhysRevB.110.214519,
  title = {Nanoscale structural correlations in a model cuprate superconductor},
  author = {Anderson, Zachary W. and Spai\ifmmode \acute{c}\else \'{c}\fi{}, Marin and Biniskos, Nikolaos and Thompson, Liam and Yu, Biqiong and Zwettler, Jack and Liu, Yaohua and Ye, Feng and Granroth, Garrett E. and Krogstad, Matthew and Osborn, Raymond and Pelc, Damjan and Greven, Martin},
  journal = {Phys. Rev. B},
  volume = {110},
  issue = {21},
  pages = {214519},
  numpages = {13},
  year = {2024},
  month = {Dec},
  publisher = {American Physical Society},
  doi = {10.1103/PhysRevB.110.214519},
  url = {https://link.aps.org/doi/10.1103/PhysRevB.110.214519}
}

@book{welberry2022,
  author = {Welberry, T.R.},
  title = {{\upshape Diffuse X-ray Scattering and Models of Disorder}},
  publisher = {Oxford University Press},
  year = {2022},
  month = {05},
  isbn = {9780198862482},
  doi = {10.1093/oso/9780198862482.001.0001},
  url = {https://doi.org/10.1093/oso/9780198862482.001.0001},
}

@article{krogstad2020reciprocal,
  title={Reciprocal space imaging of ionic correlations in intercalation compounds},
  author={Krogstad, Matthew J and Rosenkranz, Stephan and Wozniak, Justin M and Jennings, Guy and Ruff, Jacob P C and Vaughey, John T and Osborn, Raymond},
  journal={Nature Materials},
  volume={19},
  number={1},
  pages={63--68},
  year={2020},
  publisher={Nature Publishing Group UK London}
}

@article{patterson1939homometric,
  title={Homometric structures},
  author={Patterson, AL},
  journal={Nature},
  volume={143},
  number={3631},
  pages={939--940},
  year={1939},
  publisher={Nature Publishing Group UK London}
}

@article{Tucker:th0053,
  author = "Tucker, Matthew G. and Dove, Martin T. and Keen, David A.",
  title = "{Application of the reverse Monte Carlo method to crystalline materials}",
  journal = "Journal of Applied Crystallography",
  year = "2001",
  volume = "34",
  number = "5",
  pages = "630--638",
  month = "Oct",
  doi = {10.1107/S002188980100930X},
  url = {https://doi.org/10.1107/S002188980100930X},
}

@article{Tsuda_2016,
  doi = {10.7567/APEX.9.071501},
  url = {https://doi.org/10.7567/APEX.9.071501},
  year = {2016},
  month = {jun},
  publisher = {The Japan Society of Applied Physics},
  volume = {9},
  number = {7},
  pages = {071501},
  author = {Tsuda, Kenji and Tanaka, Michiyoshi},
  title = {Direct observation of the symmetry breaking of the nanometer-scale local structure in the paraelectric cubic phase of $\mathrm{Ba}\mathrm{Ti}\mathrm{O}_{3}$ using convergent-beam electron diffraction},
  journal = {Applied Physics Express},
}

@article{10.1063/4.0001037,
  author = {Kizzire, Dayton G. and Eremenko, Maksim and Tucker, Matt and Zhang, Yuanpeng},
  title = {XsymNet: Combined Exhaustive Symmetry and Machine Learning for Phase Transition Studies},
  journal = {Structural Dynamics},
  volume = {12},
  number = {5_Supplement},
  pages = {A247-A247},
  year = {2025},
  month = {10},
  issn = {2329-7778},
  doi = {10.1063/4.0001037},
  url = {https://doi.org/10.1063/4.0001037},
}

@article{Neilson:po5036,
  author = "Neilson, James R. and McQueen, Tyrel M.",
  title = "{Representational analysis of extended disorder in atomistic ensembles derived from total scattering data}",
  journal = "Journal of Applied Crystallography",
  year = "2015",
  volume = "48",
  number = "5",
  pages = "1560--1572",
  month = "Oct",
  doi = {10.1107/S1600576715016404},
  url = {https://doi.org/10.1107/S1600576715016404},
}

@article{Hamilton:iu5043,
  author = "Hamilton, Parker K. and Moya, Jaime M. and Hallas, Alannah M. and Morosan, E. and Baral, Raju and Frandsen, Benjamin A.",
  title = "{Symmetry-mode analysis for local structure investigations using pair distribution function data}",
  journal = "Journal of Applied Crystallography",
  year = "2023",
  volume = "56",
  number = "4",
  pages = "1192--1199",
  month = "Aug",
  doi = {10.1107/S1600576723005794},
  url = {https://doi.org/10.1107/S1600576723005794},
}

@article{Kerman:sc5045,
  author = "Kerman, Sean and Campbell, Branton J. and Satyavarapu, Kiran K. and Stokes, Harold T. and Perselli, Francesca and Evans, John S. O.",
  title = "{The superstructure determination of displacive distortions {\it via} symmetry-mode analysis}",
  journal = "Acta Crystallographica Section A",
  year = "2012",
  volume = "68",
  number = "2",
  pages = "222--234",
  month = "Mar",
  doi = {10.1107/S0108767311046241},
  url = {https://doi.org/10.1107/S0108767311046241},
}

@article{doi:10.1021/jacs.6b04947,
  author = {Lewis, James W. and Payne, Julia L. and Evans, Ivana Radosavljevic and Stokes, Harold T. and Campbell, Branton J. and Evans, John S. O.},
  title = {An Exhaustive Symmetry Approach to Structure Determination: Phase Transitions in $\mathrm{Bi}_{2}\mathrm{Sn}_{2}\mathrm{O}_{7}$},
  journal = {Journal of the American Chemical Society},
  volume = {138},
  number = {25},
  pages = {8031-8042},
  year = {2016},
  doi = {10.1021/jacs.6b04947},
  note ={PMID: 27248317},
  URL = {https://doi.org/10.1021/jacs.6b04947},
}

@misc{isodistort,
  author       = {Stokes, H. T. and Hatch, D. M. and Campbell, B. J.},
  title        = {{ISODISTORT}, {ISOTROPY} Software Suite},
  url          = {https://iso.byu.edu},
  urldate      = {2026-06-15},
  year = {2026}
}

@misc{isodistort_help,
  author       = {Stokes, H. T. and Campbell, B. J. and Hatch, D. M.},
  title        = {{ISODISTORT Help}},
  url          = {https://iso.byu.edu/isodistorthelp.php},
  urldate      = {2026-06-25},
  year = {2026}
}

@article{Campbell:wf5017,
  author = "Campbell, Branton J. and Stokes, Harold T. and Tanner, David E. and Hatch, Dorian M.",
  title = "{{\it ISODISPLACE}: a web-based tool for exploring structural distortions}",
  journal = "Journal of Applied Crystallography",
  year = "2006",
  volume = "39",
  number = "4",
  pages = "607--614",
  month = "Aug",
  doi = {10.1107/S0021889806014075},
  url = {https://doi.org/10.1107/S0021889806014075},
}

@article{Liu:ae5065,
  author = "Liu, Chia-Hao and Tao, Yunzhe and Hsu, Daniel and Du, Qiang and Billinge, Simon J. L.",
  title = "{Using a machine learning approach to determine the space group of a structure from the atomic pair distribution function}",
  journal = "Acta Crystallographica Section A",
  year = "2019",
  volume = "75",
  number = "4",
  pages = "633--643",
  month = "Jul",
  doi = {10.1107/S2053273319005606},
  url = {https://doi.org/10.1107/S2053273319005606},
}

@article{doi:10.1021/acs.chemmater.1c01071,
  author = {Szymanski, Nathan J. and Bartel, Christopher J. and Zeng, Yan and Tu, Qingsong and Ceder, Gerbrand},
  title = {Probabilistic Deep Learning Approach to Automate the Interpretation of Multi-phase Diffraction Spectra},
  journal = {Chemistry of Materials},
  volume = {33},
  number = {11},
  pages = {4204-4215},
  year = {2021},
  doi = {10.1021/acs.chemmater.1c01071},
  URL = {https://doi.org/10.1021/acs.chemmater.1c01071},
}

@article{doi:10.1073/pnas.2109665119,
  author = {Jordan Venderley  and Krishnanand Mallayya  and Michael Matty  and Matthew Krogstad  and Jacob Ruff  and Geoff Pleiss  and Varsha Kishore  and David Mandrus  and Daniel Phelan  and Lekhanath Poudel  and Andrew Gordon Wilson  and Kilian Weinberger  and Puspa Upreti  and Michael Norman  and Stephan Rosenkranz  and Raymond Osborn  and Eun-Ah Kim },
  title = {Harnessing interpretable and unsupervised machine learning to address big data from modern X-ray diffraction},
  journal = {Proceedings of the National Academy of Sciences},
  volume = {119},
  number = {24},
  pages = {e2109665119},
  year = {2022},
  doi = {10.1073/pnas.2109665119},
  URL = {https://www.pnas.org/doi/abs/10.1073/pnas.2109665119},
}

@article{yu2024ultrafast,
  title={Ultrafast Bragg coherent diffraction imaging of epitaxial thin films using deep complex-valued neural networks},
  author={Yu, Xi and Wu, Longlong and Lin, Yuewei and Diao, Jiecheng and Liu, Jialun and Hallmann, J{\"o}rg and Boesenberg, Ulrike and Lu, Wei and M{\"o}ller, Johannes and Scholz, Markus and Zozulya, Alexey and Madsen, Anders and Assefa, Tadesse and Bozin, Emil S. and Cao, Yue and You, Hoydoo and Sheyfer, Dina and Rosenkranz, Stephan and Marks, Samuel D. and Evans, Paul G. and Keen, David A. and He, Xi and Božović, Ivan and Dean, Mark P. M. and Yoo, Shinjae and Robinson, Ian K.},
  journal={npj Computational Materials},
  volume={10},
  number={1},
  pages={24},
  year={2024},
  publisher={Nature Publishing Group UK London}
}

@article{luo2025donut,
  title={DONUT: physics-aware machine learning for real-time X-ray nanodiffraction analysis},
  author={Luo, Aileen and Zhou, Tao and Du, Ming and Holt, Martin V and Singer, Andrej and Cherukara, Mathew J},
  journal={npj Computational Materials},
  volume={11},
  number={1},
  pages={380},
  year={2025},
  publisher={Nature Publishing Group}
}

@article{oviedo2019fast,
  title={Fast and interpretable classification of small X-ray diffraction datasets using data augmentation and deep neural networks},
  author={Oviedo, Felipe and Ren, Zekun and Sun, Shijing and Settens, Charles and Liu, Zhe and Hartono, Noor Titan Putri and Ramasamy, Savitha and DeCost, Brian L and Tian, Siyu IP and Romano, Giuseppe and Kusne, Aaron Gilad and Buonassisi, Tonio},
  journal={npj Computational Materials},
  volume={5},
  number={1},
  pages={60},
  year={2019},
  publisher={Nature Publishing Group UK London}
}

@article{samarakoon2020machine,
  title={Machine-learning-assisted insight into spin ice $\mathrm{Dy}_{2}\mathrm{Ti}_{2}\mathrm{O}_{7}$},
  author={Samarakoon, Anjana M and Barros, Kipton and Li, Ying Wai and Eisenbach, Markus and Zhang, Qiang and Ye, Feng and Sharma, V and Dun, ZL and Zhou, Haidong and Grigera, Santiago A and Batista, Cristian D and Tennant, D. Alan},
  journal={Nature Communications},
  volume={11},
  number={1},
  pages={892},
  year={2020},
  publisher={Nature Publishing Group UK London}
}

@article{guo2025ab,
  title={Ab initio structure solutions from nanocrystalline powder diffraction data via diffusion models},
  author={Guo, Gabe and Saidi, Tristan Luca and Terban, Maxwell W and Valsecchi, Michele and Billinge, Simon JL and Lipson, Hod},
  journal={Nature Materials},
  volume={24},
  number={11},
  pages={1726--1734},
  year={2025},
  publisher={Nature Publishing Group UK London}
}

@article{Proffen:gl0603,
  author = "Proffen, Th. and Billinge, S. J. L.",
  title = "{{\it PDFFIT}, a program for full profile structural refinement of the atomic pair distribution function}",
  journal = "Journal of Applied Crystallography",
  year = "1999",
  volume = "32",
  number = "3",
  pages = "572--575",
  month = "Jun",
  doi = {10.1107/S0021889899003532},
  url = {https://doi.org/10.1107/S0021889899003532},
}

@article{levanyuk1971phenomenological,
  title={Phenomenological theory of dielectric anomalies in ferroelectric materials with several phase transitions at temperatures close together},
  author={Levanyuk, AP and Sannikov, DG},
  journal={Sov. Phys. JETP},
  volume={11},
  pages={600--604},
  year={1971}
}

@article{Tasci:tu5056,
  author = "Tasci, Emre S. and Elcoro, Luis and Perez-Mato, J. Manuel and de la Flor, Gemma and Aroyo, Mois I.",
  title = "{{\it SUBGROUPS}: a computer tool at the Bilbao Crystallographic Server for the study of pseudo-symmetric or distorted structures}",
  journal = "Journal of Applied Crystallography",
  year = "2024",
  volume = "57",
  number = "5",
  pages = "1650--1666",
  month = "Oct",
  doi = {10.1107/S1600576724008070},
  url = {https://doi.org/10.1107/S1600576724008070},
}

@article{GOODENOUGH1971490,
  title = {The two components of the crystallographic transition in $\mathrm{V}\mathrm{O}_{2}$},
  journal = {Journal of Solid State Chemistry},
  volume = {3},
  number = {4},
  pages = {490-500},
  year = {1971},
  issn = {0022-4596},
  doi = {https://doi.org/10.1016/0022-4596(71)90091-0},
  url = {https://www.sciencedirect.com/science/article/pii/0022459671900910},
  author = {John B. Goodenough},
}

@article{Rogers_1993, 
  title={An X-ray diffraction study of semiconductor and metallic vanadium dioxide}, 
  volume={8}, 
  DOI={10.1017/S0885715600019448}, 
  number={4}, 
  journal={Powder Diffraction}, 
  author={Rogers, K. D.}, 
  year={1993}, 
  pages={240–244}
}

@article{PhysRevB.79.245114,
  title = {Insulator to correlated metal transition in $\mathrm{V}_{1\ensuremath{-}x}\mathrm{Mo}_{x}\mathrm{O}_{2}$},
  author = {Holman, K. L. and McQueen, T. M. and Williams, A. J. and Klimczuk, T. and Stephens, P. W. and Zandbergen, H. W. and Xu, Q. and Ronning, F. and Cava, R. J.},
  journal = {Phys. Rev. B},
  volume = {79},
  issue = {24},
  pages = {245114},
  numpages = {8},
  year = {2009},
  month = {Jun},
  publisher = {American Physical Society},
  doi = {10.1103/PhysRevB.79.245114},
  url = {https://link.aps.org/doi/10.1103/PhysRevB.79.245114}
}

@article{Davenport2021,
  title = {Fragile 3{D} Order in $\mathrm{V}_{1\ensuremath{-}x}\mathrm{Mo}_{x}\mathrm{O}_{2}$},
  author = {Davenport, Matthew A. and Krogstad, Matthew J. and Whitt, Logan M. and Hu, Chaowei and Douglas, Tyra C. and Ni, Ni and Rosenkranz, Stephan and Osborn, Raymond and Allred, Jared M.},
  journal = {Phys. Rev. Lett.},
  volume = {127},
  issue = {12},
  pages = {125501},
  numpages = {6},
  year = {2021},
  month = {Sep},
  publisher = {American Physical Society},
  doi = {10.1103/PhysRevLett.127.125501},
  url = {https://link.aps.org/doi/10.1103/PhysRevLett.127.125501}
}

@article{pouget1974dimerization,
  title={Dimerization of a linear {H}eisenberg chain in the insulating phases of $\mathrm{V}_{1\ensuremath{-}x}\mathrm{Cr}_{x}\mathrm{O}_{2}$},
  author={Pouget, JP and Launois, H and Rice, TM and Dernier, P and Gossard, A and Villeneuve, G and Hagenmuller, P},
  journal={Physical Review B},
  volume={10},
  number={5},
  pages={1801},
  year={1974},
  publisher={APS}
}

@article{Davenport2020,
  title={A crystallographic approach to the short-range ordering problem in $\mathrm{V}_{1\ensuremath{-}x}\mathrm{Mo}_{x}\mathrm{O}_{2}$ ($0.50 \le x \le 0.60$)},
  author={Davenport, Matthew A and Allred, Jared M},
  journal={ Journal of Materials Chemistry C},
  volume={8},
  number={31},
  pages={10907--10916},
  year={2020},
  publisher={Royal Society of Chemistry}
}

@article{PhysRevLett.114.097002,
  title = {Ambient Pressure Structural Quantum Critical Point in the Phase Diagram of ${({\mathrm{Ca}}_{x}{\mathrm{Sr}}_{1\ensuremath{-}x})}_{3}\mathrm{Rh}_{4}\mathrm{Sn}_{13}$},
  author = {Goh, S. K. and Tompsett, D. A. and Saines, P. J. and Chang, H. C. and Matsumoto, T. and Imai, M. and Yoshimura, K. and Grosche, F. M.},
  journal = {Phys. Rev. Lett.},
  volume = {114},
  issue = {9},
  pages = {097002},
  numpages = {5},
  year = {2015},
  month = {Mar},
  publisher = {American Physical Society},
  doi = {10.1103/PhysRevLett.114.097002},
  url = {https://link.aps.org/doi/10.1103/PhysRevLett.114.097002}
}

@article{Upreti2022,
  title={Order-Disorder Transitions in $(\mathrm{Ca}_{x}\mathrm{Sr}_{1\ensuremath{-}x})_{3}\mathrm{Rh}_{4}\mathrm{Sn}_{13}$},
  author={Upreti, Puspa and Krogstad, Matthew and Haley, Charlotte and Anitescu, Mihai and Rao, Vishwas and Poudel, Lekh and Chmaissem, Omar and Rosenkranz, Stephan and Osborn, Raymond},
  journal={Physical Review Letters},
  volume={128},
  number={9},
  pages={095701},
  year={2022},
  publisher={APS}
}

@article{Toby_2006, 
  title={R factors in {R}ietveld analysis: How good is good enough?}, 
  volume={21}, 
  DOI={10.1154/1.2179804}, 
  number={1}, 
  journal={Powder Diffraction}, 
  author={Toby, Brian H.}, 
  year={2006}, 
  pages={67–70}
}

@article{doi:10.1021/acs.chemmater.0c03190,
  author = {Mattei, Gerard S. and Dagdelen, John M. and Bianchini, Matteo and Ganose, Alex M. and Jain, Anubhav and Suard, Emmanuelle and Fauth, Francois and Masquelier, Christian and Croguennec, Laurence and Ceder, Gerbrand and Persson, Kristin A. and Khalifah, Peter G.},
  title = {Enumeration as a tool for structure solution: a materials genomic approach to solving the cation-ordered structure of $\mathrm{Na}_{3}\mathrm{V}_{2}(\mathrm{PO}_{4})_{2}\mathrm{F}_{3}$},
  journal = {Chemistry of Materials},
  volume = {32},
  number = {20},
  pages = {8981-8992},
  year = {2020},
  doi = {10.1021/acs.chemmater.0c03190},
  URL = {https://doi.org/10.1021/acs.chemmater.0c03190},
}

@inproceedings{10.5555/3295222.3295387, 
  author = {Lakshminarayanan, Balaji and Pritzel, Alexander and Blundell, Charles}, 
  title = {Simple and scalable predictive uncertainty estimation using deep ensembles}, 
  year = {2017}, 
  isbn = {9781510860964}, 
  publisher = {Curran Associates Inc.}, 
  address = {Red Hook, NY, USA}, 
  booktitle = {{\upshape Proceedings of the 31st International Conference on Neural Information Processing Systems}}, 
  pages = {6405–6416}, 
  numpages = {12}, 
  location = {Long Beach, California, USA}, 
  series = {NIPS'17}
}

@inproceedings{10.5555/3305381.3305518, 
  author = {Guo, Chuan and Pleiss, Geoff and Sun, Yu and Weinberger, Kilian Q.}, 
  title = {On calibration of modern neural networks}, 
  year = {2017}, 
  publisher = {JMLR.org}, 
  booktitle = {{\upshape Proceedings of the 34th International Conference on Machine Learning - Volume 70}}, 
  pages = {1321–1330}, 
  numpages = {10}, 
  location = {Sydney, NSW, Australia}, 
  series = {ICML'17}
}

@article{maffettone2021crystallography,
  title={Crystallography companion agent for high-throughput materials discovery},
  author={Maffettone, Phillip M and Banko, Lars and Cui, Peng and Lysogorskiy, Yury and Little, Marc A and Olds, Daniel and Ludwig, Alfred and Cooper, Andrew I},
  journal={Nature Computational Science},
  volume={1},
  number={4},
  pages={290--297},
  year={2021},
  publisher={Nature Publishing Group US New York}
}

@misc{MAPsymm2026,
  author       = {Yusu Wang},
  title        = {{MAPsymm: A tool for symmetry-constrained machine learning on 3D-$\Delta$PDFs}},
  year         = {2026},
  publisher    = {GitHub},
  journal      = {GitHub repository},
  howpublished = {\url{https://github.com/axmas-anl/MAPsymm}},
}

@article{TRUCHON200896,
  title = {Borda and the maximum likelihood approach to vote aggregation},
  journal = {Mathematical Social Sciences},
  volume = {55},
  number = {1},
  pages = {96-102},
  year = {2008},
  issn = {0165-4896},
  doi = {https://doi.org/10.1016/j.mathsocsci.2007.08.001},
  url = {https://www.sciencedirect.com/science/article/pii/S0165489607000789},
  author = {Michel Truchon}
}

\end{document}